\documentclass[a4,11pt]{article}
\usepackage[margin=1in]{geometry}
\usepackage{subcaption}
\usepackage{amsmath}
\usepackage{hyperref}
\usepackage{amssymb}
\usepackage{braket}
\usepackage{upgreek}
\usepackage{graphicx}
\usepackage{float}
\usepackage{cite}
\usepackage{esvect}
\usepackage{caption}
\usepackage{epsfig, graphicx, subfloat, float}
\usepackage{latexsym}
\usepackage{mathrsfs}
\usepackage{epstopdf}
\usepackage{authblk}
\usepackage{color}
\usepackage[usenames]{xcolor}
\graphicspath{Image/}
\begin{document}
\pagenumbering{arabic}

\title{Gravitational Baryogenesis from Thermodynamic Modifications in Rainbow Gravity}
\author[1]{ H. Mohseni Sadjadi\footnote{mohsenisad@ut.ac.ir}}
\author[2]{P. Goodarzi \footnote{parviz.goodarzi@abru.ac.ir}}
\author[1]{R. Darabi \footnote{roshanak.darabi@ut.ac.ir}}
\affil[1]{ Department of Physics, University of Tehran, Tehran, Iran}
\affil[2]{Department of Physics, Faculty of Basic Sciences, Ayatollah Boroujerdi University, Boroujerd, Iran}
\maketitle

\begin{abstract}

We investigate gravitational baryogenesis within rainbow gravity, focusing on the effects of modified thermodynamics rather than modifications to the Friedmann equations. We show that rainbow-induced corrections to the thermodynamic properties of relativistic particles lead to a deviation from the standard radiation equation of state, resulting in a nonvanishing trace of the energy-momentum tensor. This, in turn, induces a nonzero Ricci scalar and its time derivative, providing a source for baryon asymmetry through the derivative coupling between the Ricci scalar and the baryon current. We derive the resulting baryon to entropy ratio and examine the conditions under which the observed baryon asymmetry can be reproduced. Our results demonstrate the potential of modified thermodynamics in rainbow gravity to generate baryon asymmetry during the radiation-dominated era.
\end{abstract}

\section{Introduction}

The origin of the observed baryon asymmetry of the Universe remains one of the most important open problems in cosmology and particle physics. The Standard Model of particle physics, despite its success, cannot generate a sufficiently large asymmetry, and the Sakharov conditions \cite{Sakharov} require physics beyond the Standard Model. Among the many proposed mechanisms, gravitational baryogenesis \cite{Davoudiasl,gb1,gb2,gb3,gb4,gb5,gb6,gb7} has attracted considerable attention because it ties the generation of the baryon asymmetry to the gravitational dynamics of the early Universe. In its original form, a coupling between the baryon current and the derivative of the Ricci scalar leads to a chemical potential for baryons, which in turn generates a net baryon number in thermal equilibrium.

In the standard radiation-dominated era, the Ricci scalar vanishes in Friedmann-Lemaitre-Robertson-Walker (FLRW) metric with a radiation fluid, and hence no asymmetry is produced. This is one of the reasons that gravitational baryogenesis is considered in the presence of modified gravity \cite{m1,m2,m3,m4,m5,m6,m7,m8,m9,m10,m11,m12,m13,m14,m15,m16,m17,m18}.

Rainbow gravity \cite{Smolin1} is a phenomenological framework in which the space time geometry depends on the energy of the probe particle. The modified dispersion relation leads to an energy-dependent metric. The rainbow functions encode the deviations from standard relativity. In the cosmological context, the one-parameter family of metrics is reduced to a single effective background by identifying the probe energy with the mean energy of the radiation bath \cite{Ling,ensemble}, which is a function of the equilibrium temperature and provides a consistent framework for cosmology. This procedure has been also used in rainbow black-hole thermodynamics \cite{black,black1}.

Gravitational baryogenesis in rainbow cosmology has been investigated in Refs. \cite{m2,m15,m18}, where Friedmann equations arising from rainbow gravity, or from other modified-gravity theories formulated in the rainbow framework, were employed to generate a nonvanishing baryon asymmetry during the radiation-dominated era. In these approaches, the departure from the standard radiation-era result originates from modifications to the cosmological gravitational dynamics. In the present work, we explore a complementary mechanism: we show that although Friedmann equations do not contribute to the baryon asymmetry, the thermodynamic effects of rainbow gravity can themselves provide a source of gravitational baryogenesis. In particular, the energy-dependent metric modifies the particle density of states through the modified dispersion relation, thereby altering the thermodynamic properties of the radiation bath. This leads to a deviation from the conformal equation of state, $w=1/3$, and consequently generates a nonvanishing Ricci scalar and its time derivative even within the standard Einstein-gravity framework during radiation dominated era.

The paper is organized as follows. In Sec. \ref{sec:flrw}, we present the FLRW metric in rainbow gravity and derive the Friedmann equations. In Sec. \ref{sec:thermo}, we discuss the thermodynamics of the radiation fluid in detail, including the density of states and the evaluation of the relevant integrals. In Sec. \ref{sec:baryo}, we compute the net baryon number and the baryon-to-entropy ratio and perform a numerical analysis and by comparing our result with the observed baryon asymmetry, constrain the parameter space. We conclude our results in Sec.~\ref{sec:conclusions}.

Throughout, we use units with $\hbar = c = k_B = 1$.

\section{Rainbow Gravity and Friedmann Equations}\label{sec:flrw}

In rainbow gravity, we use the modified dispersion relation \cite{Smolin1}
\begin{equation}\label{1}
f^2(x) \epsilon^2-g^2(x)p^2=m^2,
\end{equation}
where $x=\frac{\epsilon}{M}$, and $M$ is an energy scale. The rainbow functions $f(x)$ and $g(x)$ encode the deviations from standard relativity. This leads to an energy-dependent metric.
The spacetime metric is constructed from the energy-dependent frame basis, denoted by $\tilde{e}$. The basis vectors $e_\mu$ are related to the energy-independent frame basis $\tilde{e}_\mu$ by \cite{Smolin2}
\begin{equation}\label{2}
e_0 = \frac{1}{f(x)}\tilde{e}_0, \qquad e_i = \frac{1}{g(x)}\tilde{e}_i.
\end{equation}
The metric is then $g^{\mu\nu} = \eta^{\mu\nu} e_\mu \otimes e_\nu$.
For a spatially flat FLRW universe, the energy-dependent metric experienced by a particle is then
\begin{equation}\label{3}
ds^2(\epsilon) = -\frac{dt^2}{f^2(x)} + \frac{a^2(t)}{g^2(x)}(dr^2 + r^2 d\Omega^2),
\end{equation}
where $a(t)$ is the coordinate scale factor and $x = \epsilon/M$.

In a cosmological setting, where the universe is filled with a thermal bath at temperature $T$ of relativistic particles whose the mean energy is proportional to $T$, we may introduce effective temperature-dependent rainbow functions, $f_{\rm eff}(T)$ and $g_{\rm eff}(T)$ to obtain a single effective cosmological metric for the FLRW Universe  \cite{Ling,ensemble}. These functions characterize the effective geometry associated with the thermal ensemble. The corresponding phenomenological effective cosmological metric can then be written as
\begin{equation}\label{4}
ds^2 = -\frac{dt^2}{f^2_{\rm eff}(T)} + \frac{a^2(t)}{g^2_{\rm eff}(T)}(dr^2 + r^2 d\Omega^2).
\end{equation}
This procedure is valid as long as the radiation bath is in thermal equilibrium with a well-defined temperature $T$. The effective metric components might also be expressed as functions of the Hubble parameter \cite{Fried}.  The physical scale factor is
\begin{equation}\label{5}
A := \frac{a(t)}{g_{eff}(T)},
\end{equation}
and the cosmic time $\tau$ is defined by
\begin{equation}\label{6}
d\tau = \frac{dt}{f_{eff}(T(t))}.
\end{equation}
The physical Hubble parameter is then
\begin{equation}\label{7}
\mathcal{H} = \frac{A'}{A},
\end{equation}
where a prime denotes a derivative with respect to the cosmic time $\tau$. By writing the metric (\ref{4}) as
\begin{equation}\label{8}
ds^2 = -d\tau^2 + A^2(\tau) \left( dr^2 + r^2 d\Omega^2 \right),
\end{equation}
one obtains the Friedmann equations:
\begin{equation}\label{9}
\mathcal{H}^2=f_{eff}^2(T)(H- K)^2=\frac{1}{3M_P^2}\rho,
\end{equation}
and
\begin{equation}\label{10}
\mathcal{H}' =f_{eff}(T)\left(\dot{f}_{eff}(T)(H-K)+ f_{eff}(T)(\dot{H}-\dot{K})\right)=-\frac{1}{2M_P^2}(P+\rho),
\end{equation}
where $H=\frac{\dot{a}}{a}$, $K=\frac{\dot{g}_{eff}(T)}{g_{eff}(T)}$ and a dot means $\frac{d}{dt}$. $M_p$ is the reduced Planck mass $M_p \simeq 2.435 \times 10^{18} GeV$. These are the same equations obtained in \cite{Ling}.
The continuity equation derived from Friedmann equations is
\begin{equation}\label{11}
\rho'+3\mathcal{H}(P+\rho)=0.
\end{equation}
For $f_{eff}=g_{eff}=1$ we obtain usual Friedmann equations for the Hubble parameter $H$.

The precise statistical prescription used to define the cosmological effective rainbow functions is not essential for the subsequent analysis. In what follows, we focus on the modifications induced by rainbow gravity in the thermodynamic properties of the radiation bath, which are the relevant ingredients for studying gravitational baryogenesis.
\section{Thermodynamics of the Radiation Fluid in Rainbow Gravity}\label{sec:thermo}
In rainbow gravity, the thermodynamics of the radiation fluid is also modified. Using the relation $p = \epsilon f$ and following the standard statistical-mechanical methods, one obtains the density of states as
\begin{equation}\label{12}
\tilde{g}(\epsilon)=g_s\frac{V\epsilon^2 f^3}{2\pi^2 g^3}\left(1+\frac{\epsilon f'}{f}-\frac{\epsilon g'}{g}\right),
\end{equation}
where $g_s$ is the relativistic degrees of freedom and $V$ is the volume, and a prime over a rainbow functions mean derivative with respect to the energy $\epsilon$. To go further, we adopt rainbow functions
\begin{equation}\label{13}
f^2(x)=1-\frac{\epsilon^2}{M^2},\,\,\, g(x)=1,
\end{equation}
which are among the most commonly studied choices \cite{Ling},\cite{Fried}. $M$ is the energy scale of rainbow gravity and $\epsilon<M$.
For the adopted rainbow dispersion relation, $p(\epsilon)=\epsilon\sqrt{1-\epsilon^2/M^2}$, the momentum is not a monotonically increasing function of energy over the entire interval $0\leq\epsilon\leq M$. In particular, $dp/d\epsilon$ changes sign at $\epsilon=\frac{M}{\sqrt{2}}$. To ensure a positive density of states and a single-valued energy-momentum correspondence, we restrict our statistical description to the low-energy branch, $0\leq\epsilon\leq  \frac{M}{\sqrt{2}}$, on which $\frac{dp}{d\epsilon}\geq0$. Since we will work in the regime $T\ll M$, the upper integration limit can subsequently be extended to infinity when evaluating the asymptotic thermodynamic integrals, up to exponentially suppressed corrections.

The energy density is then given by
\begin{equation}\label{14}
\rho = \frac{1}{V}\int_0^{\frac{M}{\sqrt2}} \frac{\epsilon \, \tilde{g}(\epsilon)}{e^{\epsilon/T} \pm 1} \, d\epsilon,
\end{equation}
and the pressure is
\begin{equation}\label{15}
P = \pm\frac{T}{V}\int_0^{\frac{M}{\sqrt2}} \ln\left(1 \pm e^{-\epsilon/T}\right)\tilde{g} \, d\epsilon,
\end{equation}
where the positive (negative) sign corresponds to fermions (bosons), and $T$ is the equilibrium temperature.

By computing (\ref{14}) we find
\begin{equation}\label{16}
\rho=\frac{g_s T^4}{2\pi^2}\int_0^\frac{M}{\sqrt{2}T}\frac{\sqrt{(1-y^2\theta^2)}(1-2y^2\theta^2)y^3}{e^y\pm 1}dy,
\end{equation}
where $y=\frac{\epsilon}{T}$ and $\theta=\frac{T}{M}$. In the limit $T\ll M$, we obtain the total energy density as
\begin{equation}\label{17}
\rho=\frac{\pi^2}{30}g_*T^4\left(1- \frac{\frac{100}{21}g_b+\frac{775}{168}g_f}{g_*}\pi^2\frac{T^2}{M^2}+\mathcal{O}\left(\frac{T^4}{M^4} \right)\right),
\end{equation}
in which $g_*=g_b+\frac{7}{8}g_f$, where  $g_b=g_s(bosons)$, and $g_f=g_s(fermions)$ are relativistic degrees of freedom for bosons and fermions.
In the same way for the pressure, (\ref{15}), we find:
\begin{equation}\label{18}
P=\frac{\pi^2}{90}g_*T^4 \left(1- \frac{\frac{20}{7}g_b+\frac{155}{56}g_f}{g_*}\pi^2\frac{T^2}{M^2}+\mathcal{O}\left(\frac{T^4}{M^4} \right)\right).
\end{equation}
The equation of state (EoS) parameter is now
\begin{equation}\label{19}
w=\frac{1}{3}\left(1+\Omega\frac{T^2}{M^2}+\mathcal{O}\left(\frac{T^4}{M^4} \right)\right),
\end{equation}
where
\begin{equation}\label{20}
\Omega=30\pi^2\frac{32g_b+31g_f}{504g_b+441g_f}.
\end{equation}
This shows deviation of radiation Eos parameter from $\frac{1}{3}$.

Equipped with these relations we will try to study gravitational baryogenesis in the radiation dominated era in the next section.

\section{Gravitational Baryogenesis}\label{sec:baryo}

In the gravitational baryogenesis, an effective $CP$ violating interaction between a baryonic current and the Ricci scalar is introduced through the term \cite{Davoudiasl}
\begin{equation}\label{21}
\frac{1}{M_*^2}\int d^4x \sqrt{-g} (\partial_\mu \mathcal{R}) J^\mu,
\end{equation}
where $M_*$ denotes the effective cutoff scale. In FLRW universe, the time dependence of the Ricci scalar induces an effective chemical potential for baryons and antibaryons, with opposite signs. To study this, by using  (\ref{3}) we may write
\begin{equation}\label{22}
\frac{1}{M_*^2}(\partial_\mu R)J^\mu=\frac{1}{M_*^2}\dot{R}f_{eff}(n_b-n_{\bar{b}}),
\end{equation}
where we have used $J^0=n U^0$, in which $U^\mu=(f_{eff},0,0,0)$ is the four velocity in the comoving frame, and $n_b$ is baryon number density.
As a result, this coupling induces an effective chemical potential for baryons and antibaryons
\begin{equation}\label{23}
\mu_B = -\mu_{\bar B}=f_{eff}\frac{\dot{R}}{M_*^2}=\frac{R'}{M_*^2}.
\end{equation}
This effective chemical potential leads to a nonvanishing baryon asymmetry, even when the universe is in thermal equilibrium.
The net baryon number density is given by
\begin{equation}\label{24}
n_B:=n_b-n_{\bar{b}}= \int_0^M\tilde{g}(\epsilon)\left(\frac{1}{1+e^{\frac{\epsilon-\mu_B}{T}}}-\frac{1}{1+e^{\frac{\epsilon+\mu_B}{T}}}\right)d\epsilon,
\end{equation}
where $\tilde{g}(\epsilon)$ is the density of baryonic states. Thus in the radiation dominated regime, where $|\mu_B| \ll T$, by using (\ref{12}), (\ref{13}), we obtain
\begin{equation}\label{25}
n_B=\frac{g_B \mu_B}{\pi^2 T}\int_0^M\epsilon^2 f^3\left(1+\epsilon \frac{f'}{f}\right)\frac{e^{\frac{\epsilon}{T}}}{(1+e^{\frac{\epsilon}{T}})^2}d\epsilon,
\end{equation}
where $g_B$ is intrinsic baryonic relativistic degrees of freedom. Performing perturbatively the integration for $T\ll M$, we arrive at
\begin{equation}\label{26}
n_B=\frac{\mu_B g_B T^2}{6}\left(1-\frac{7}{2}\pi^2\frac{T^2}{M^2}+\mathcal{O}\left( \frac{T^4}{M^4}\right)\right).
\end{equation}
This reduces to the well known result $n_B=\frac{g_B}{6}\mu_B T^2$ in the unmodified model. Using (\ref{23}) we find
\begin{equation}\label{27}
n_B=\frac{g_B R' T^2}{6 M_*^2}\left(1-\frac{7}{2}\pi^2\frac{T^2}{M^2}+\mathcal{O}\left( \frac{T^4}{M^4}\right)\right),
\end{equation}
with $g_B$ denoting the intrinsic degrees of freedom of baryons and $g_B\sim\mathcal{O}(1)$ \cite{Davoudiasl}. If $ R'\neq 0$, this effective chemical potential leads to a nonvanishing baryon asymmetry, even when the universe is in thermal equilibrium. Now let us compute $R'$.
From (\ref{3}), we derive
\begin{equation}\label{28}
R=6\mathcal{H}'+12\mathcal{H}^2=\frac{1}{M_p^2}(1-3w)\rho
\end{equation}
Therefore using the continuity equation (\ref{11}), we have
\begin{equation}\label{29}
R'=-\frac{\sqrt{3}}{M_p^3}(1+w)(1-3w)\rho^{\frac{3}{2}}-\frac{3}{M_p^2}w'\rho.
\end{equation}
We note that (\ref{29}) is exactly the same as $\dot{R}$ obtained for ordinary model \cite{gb3}. So the Friedmann equation in rainbow gravity does not influence gravitational baryogenesis, but as we will see, thermodynamic modifications do.

In our rainbow-gravity scenario, the thermodynamic modifications effectively provide a non-zero $(1-3w)$ even when the background equation of state is radiation-like.
Therefore in the  rainbow gravity $R'$ is not zero, due to contribution from  $1-3w$ and also from $w'$.
By using (\ref{19}), we may write
\begin{eqnarray}\label{30}
R'&=&\frac{4\Omega}{\sqrt{3}M_p^3}\frac{T^2}{M^2}\rho^{\frac{3}{2}}
\left(1-M_p\frac{\sqrt{3}}{4}\frac{(T^2)'}{T^2}\rho^{-\frac{1}{2}}\right)\nonumber \\
&=&\frac{6\Omega}{\sqrt{3}M_p^3}\frac{T^2}{M^2}\rho^{\frac{3}{2}}+\mathcal{O}(\frac{T^4}{M^4}).
\end{eqnarray}

It is convenient to normalize $n_B$ by the entropy density:
\begin{equation}\label{31}
Y:=\frac{n_B}{s}.
\end{equation}
From (\ref{15}), and (\ref{16}), $s$ is derived as
\begin{equation}\label{32}
s=\frac{P+\rho}{T}=\frac{2\pi^2T^3}{45}g_*\left(1-\mathcal{S}\frac{T^2}{M^2}+\mathcal{O}(\frac{T^4}{M^4}\right),
\end{equation}
where $\mathcal{S}=\frac{15}{112}\pi^2\frac{32g_b+31g_f}{g_*}$.

Finally collecting  all the results, we derive
\begin{equation}\label{33}
Y= \frac{\sqrt{10}\pi^3 g_B(32g_b+31g_f)\sqrt{(g_b+\frac{7}{8}g_f)}}{672g_b+588g_f}\frac{T_D^7}{M^2M_p^3M_{*}^2},
\end{equation}
The decoupling temperature $T_D$ is the temperature below which baryon-number-violating interactions become ineffective, causing the generated baryon asymmetry to freeze out and remain approximately constant during subsequent cosmological evolution.

Taking into account all degrees of freedom for Standard Model particles, i.e $g_b=28,\,\,\, g_f=90$, and setting $g_B=4$, we obtain
 \begin{equation}\label{34}
Y\simeq 208.22 \frac{T_D^7}{M^2M_p^3M_{*}^2}
\end{equation}
 $M_*$ is the scale associated with the baryon-number-violating interaction, $M$ is the rainbow energy scale and $T_D\ll M$ is the temperature at which the asymmetry is frozen in. In the present analysis,
 for the effective baryonic degrees of freedom, we adopt $g_B=4$. This choice is motivated by considering the high temperature radiation dominated universe, in which all six quark flavors can be treated as relativistic. Each quark flavor has three color and two spin degrees of freedom and carries baryon number $1/3$. The baryon-number susceptibility, $\chi_{B}$, of an ideal quark gas is given by
$\chi_{B}=N_c N_f/27$ \cite{Meg}, where $N_c$ and $N_f$ are numbers of colors and flavors. Consequently, for $N_c=3$ and $N_f=6$, one obtains $\chi_{B}=2/3$. Using (\ref{26}) at the leading order, this yields $g_B^{\rm eff}=4$.

Rather than treating the freeze-out temperature  $T_D$ as a free parameter, we can determine it from the decoupling condition for baryon-number-violating interactions, following the standard treatment of gravitational baryogenesis. We assume that $B$-violating interactions are generated by an operator $\mathcal{O}_B$ of mass dimension $D = 4 + n$ \cite{Davoudiasl}, with rate
\begin{equation}\label{35}
\Gamma_B = \frac{T^{2n+1}}{M_B^{2n}},
\end{equation}
where $M_B$ is the mass scale associated with $\mathcal{O}_B$. Decoupling occurs when $\Gamma_B \sim \mathcal{H}$. In the radiation-dominated era, and for $T\ll M$, we have
\begin{equation}\label{36}
\mathcal{H}\simeq \sqrt{\frac{\pi^2 g_*}{90}}\frac{T^2}{M_p},
\end{equation}
so the decoupling condition reads
\begin{equation}\label{37}
\frac{T_D^{2n+1}}{M_B^{2n}} \simeq \sqrt{\frac{\pi^2 g_*}{90}}\frac{T_D^2}{M_p}.
\end{equation}
Solving for $T_D$ gives
\begin{equation}\label{38}
T_D \simeq \left( \sqrt{\frac{\pi^2 g_*}{90}} \right)^{\frac{1}{2n-1}} \left( \frac{M_B^{2n}}{M_p} \right)^{\frac{1}{2n-1}}.
\end{equation}
For the simplest case $n = 1$ (dimension-five operator), this reduces to
\begin{equation}\label{39}
T_D \simeq \sqrt{\frac{\pi^2 g_*}{90}} \, \frac{M_B^2}{M_p}.
\end{equation}
Substituting (\ref{39}) into (\ref{34}), the baryon-to-entropy ratio becomes
\begin{equation}\label{40}
Y\simeq 11.6\times 10^5\frac{M_B^{14}}{M^2M_{*}^2M_p^{10}}
\end{equation}
Thus the final asymmetry is controlled by the baryon-violating scale $M_B$, the cutoff scale $M_*$, the rainbow scale $M$, and the reduced Planck mass $M_p$, with the freeze-out temperature  $T_D$ determined dynamically by the decoupling condition.

\begin{figure}[H]
 \centering
\includegraphics[width=0.9\textwidth]{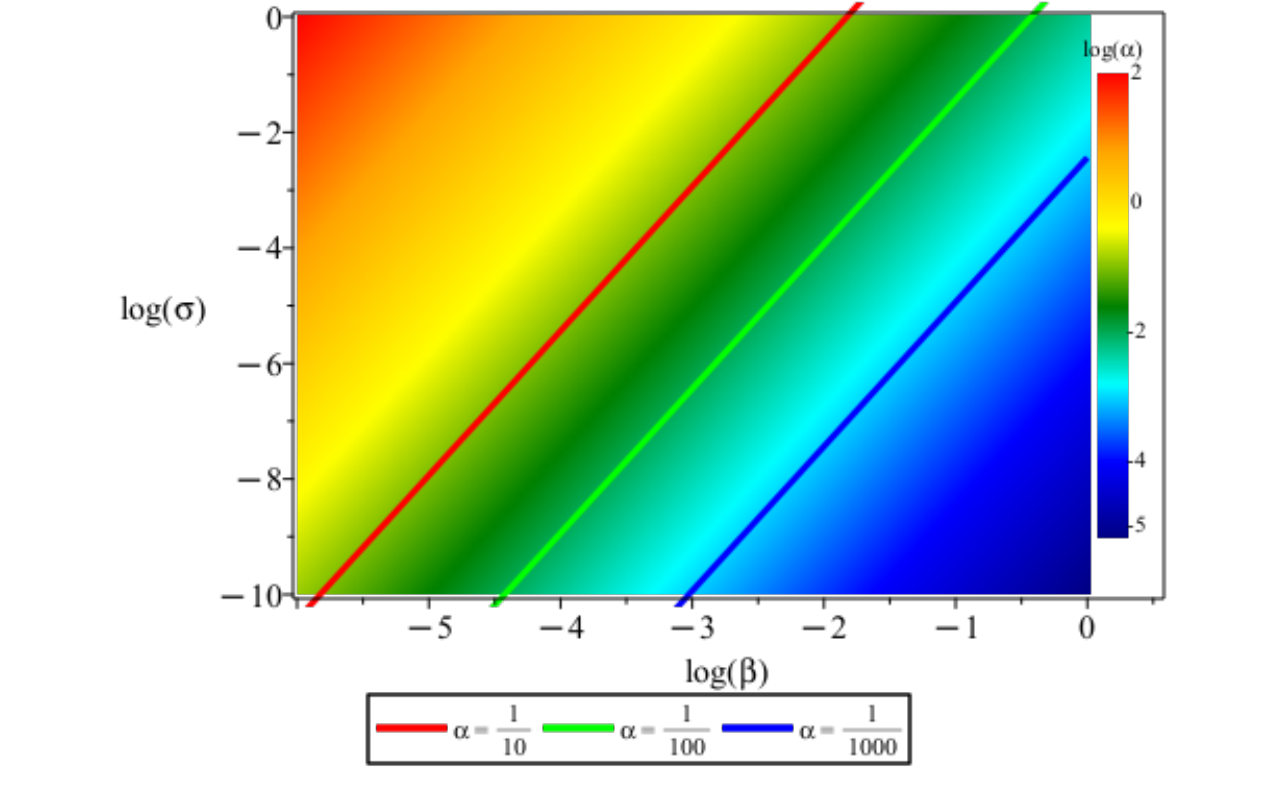}
\caption{Parameter space in the $(\beta,\sigma)$ plane, where $\beta=M/M_p$ and $\sigma=M_*/M_p$. The color gradient represents the value of $\log(\alpha)$, with $\alpha=M_B^2/(MM_p)$, as determined by the baryon asymmetry condition. The blue, green, and red curves correspond to $\alpha=0.001, 0.01, 0.1$, respectively.}
\label{fig1}
\end{figure}

To compare the theoretical prediction with observation, we use the Planck 2018 value for the baryon-to-photon ratio \cite{Planck}:
\begin{equation}\label{41}
\eta_B = (6.104 \pm 0.058) \times 10^{-10}.
\end{equation}
Since \(n_b/s = \eta_B/7.04\) for the entropy density today, the observed baryon-to-entropy ratio is approximately
\begin{equation}\label{42}
Y_{\text{obs}} \simeq 8.7 \times 10^{-11}.
\end{equation}
The allowed region for our model parameters is then
\begin{equation}\label{43}
\frac{M_B^{14}}{M^2 M_*^2 M_P^{10}}\simeq 7.5\times 10^{-17},
\end{equation}
with conditions $M<M_p$ and $M_*<M_p$, and  $T^2_D\ll M^2$, which leads to $M_B^4\ll M^2 M^2_p$. To illustrate the parameter space compatible with the observed baryon asymmetry, we introduce the dimensionless parameters
$\alpha=\frac{M_B^2}{M M_p},\quad \beta=\frac{M}{M_p}, \quad \sigma=\frac{M_*}{M_p}$. In terms of these parameters, the condition required to reproduce the observed baryon asymmetry takes the form
\begin{equation}\label{44}
\frac{\alpha^7\beta^5}{\sigma^2} \simeq 7.5\times10^{-17}.
\end{equation}
For fixed values of $\alpha$, this equation determines a relation between $\beta$ and $\sigma$, which can be expressed as
\begin{equation}\label{45}
\sigma\simeq\left(
\frac{\alpha^7\beta^5}{7.5\times10^{-17}}
\right)^{1/2}.
\end{equation}
Fig.(\ref{fig1})  displays the resulting parameter space, with the color gradient indicating the magnitude of $\alpha$. The three colored curves represent fixed values of
this parameter and therefore provide reference boundaries for different degrees of hierarchy.
In particular, the condition $M_B^4\ll M^2M^2_p$, which corresponds to  $\alpha^2\ll 1$, is implemented by adopting the restrictive numerical criterion $\alpha<0.1$. Accordingly, the region below the red curve represents the parameter combinations satisfying this condition, while the region above it is excluded by the adopted hierarchy criterion. The additional mass-scale requirements $M_B\lesssim M_p$, $M\lesssim M_p$, and $M_*\lesssim M_p$ are also imposed. This representation illustrates the range of mass scales compatible with the observed baryon asymmetry and the assumed hierarchy used in our approximation.

For the cutoff scale one can consider $M_* \sim M_p$, as expected in an effective theory of quantum gravity, although lower values are also possible. Nevertheless, as is  pointed out in \cite{Davoudiasl}, a sub-Planckian value is also possible in certain particle-physics realizations. On the other hand, for a dimension-five baryon-number-violating operator, the characteristic scale $M_B$ is typically around $10^{14}\,\mathrm{GeV}$, with values extending approximately from $10^{13}$ to $10^{17} \mathrm{GeV}$ in the parameter space considered in \cite{Davoudiasl}. These values depend on the cosmological equation of state and reheating temperature.

\section{Conclusion}\label{sec:conclusions}
In this work, we have investigated gravitational baryogenesis in the framework of rainbow gravity, focusing on the role of modified thermodynamic properties of the radiation bath. In contrast to approaches in which a nonvanishing baryon asymmetry is attributed to modifications of the cosmological gravitational dynamics, we have demonstrated that rainbow-induced modifications of the particle dispersion relation and the corresponding density of states can provide an independent mechanism for generating the asymmetry. In particular, these modifications affect the energy density, pressure, entropy density, and equation-of-state parameter of the radiation fluid. The resulting departure from the conformal relation $P=\rho/3$ generates a nonvanishing trace of the energy-momentum tensor and, through the standard Einstein field equations, a time-dependent Ricci scalar. Consequently, the gravitational-baryogenesis mechanism can operate during the radiation-dominated era without requiring modifications to the standard Friedmann equations.

Using the thermodynamic quantities derived from the rainbow-modified density of states, we have calculated the net baryon number density and the corresponding baryon-to-entropy ratio. We have then compared the resulting asymmetry with its observed value and examined the constraints this imposes on the relevant energy scales. The parameter-space analysis illustrates that the observed baryon asymmetry can be accommodated within the considered framework, provided that the assumed hierarchy among the energy scales is respected. In particular, the validity of the perturbative thermodynamic expansion requires the decoupling temperature to be sufficiently smaller than the rainbow scale, $T_D\ll M$. Thus, the result should be understood within the regime in which the low-energy expansion of the rainbow-modified thermodynamic quantities is reliable.

Our findings highlight a complementary role of rainbow gravity in gravitational baryogenesis: it can affect the generation of the baryon asymmetry through the microscopic thermodynamic properties of the cosmic radiation fluid. This provides a distinct perspective on the origin of a nonzero baryon asymmetry in the radiation-dominated era. Several extensions of the present analysis would be worthwhile. These include investigating other choices of rainbow functions, examining the sensitivity of the asymmetry to the particle content and the associated degrees of freedom, and incorporating the mechanism into concrete particle-physics models of baryon-number violation. Such studies could further clarify the phenomenological implications and the range of validity of thermodynamically induced gravitational baryogenesis in rainbow gravity.


\begin{thebibliography}{9}
\bibitem{Sakharov}
A. D. Sakharov, JETP Lett. \textbf{5}, 24 (1967).
\bibitem{Davoudiasl}
H. Davoudiasl, R. Kitano, G. D. Kribs, H. Murayama, and P. J. Steinhardt, Phys. Rev. Lett. 93, 201301 (2004), [arXiv: 0403019 [hep-ph]].
\bibitem{gb1}M.C. Bento, R. G. Felipe, N .M. C. Santos, Phys.Rev.D 71, 123517 (2005) 123517,  [arXiv:0504113 [hep-ph]].
\bibitem{gb2}G. Lambiase, G. Scarpetta, Phys. Rev. D 74, 087504 (2006), [arXiv:0610367 [astro-ph]].
\bibitem{gb3}H .Mohseni Sadjadi, Phys. Rev. D 76, 123507 (2007), [arXiv:0709.0697 [gr-qc]].
\bibitem{gb4}H. Mohseni Sadjadi,  Phys. Rev. D 77 (2008) 103501, [arXiv:0710.3308 [gr-qc]].
\bibitem{gb5}M. A. Mojahed, K. Schmitz, Xun-Jie Xu, Phys. Rev. D 111, 055005 (2025), [arXiv:2409.10605 [hep-ph]].
\bibitem{gb6}G. G. Luciano, E. N. Saridakis,  JCAP 01 (2026) 039, [arXiv:2511.01693 [gr-qc]].
\bibitem{gb7}D. S. Pereira, B. A. Fernandes, J. P. Mimoso, 	Phys. Lett. B 877, 140471 (2026), [arXiv:2603.11837 [gr-qc]].
\bibitem{m1}A. De Felice, Shinji Tsujikawa,  Living Rev.Rel. 13 (2010) 3,  arXiv: 1002.4928 [gr-qc].
\bibitem{m2}P. Goodarzi, JHEP 02 (2026) 029, [arXiv: 2508.16955 [gr-qc]].
\bibitem{m3}G. Chakraborty, H. Kaur, N. Gupta,  Int. J. Mod. Phys. A 41, 2636007 (2026).
\bibitem{m4}S. D. Odintsov, V. K. Oikonomou, 	Phys.Lett. B 760, 259 (2016), arXiv:1607.00545 [gr-qc].
\bibitem{m5}V. K. Oikonomou , E. N. Saridakis, Phys. Rev. D 94, 124005 (2016), arXiv:1607.08561 [gr-qc].
\bibitem{m6}A. M. Sultan, A. Jawad, H. U. Rehman, N. Myrzakulov, S. Shaymatov, Phys. Dark Universe 51, 102211 (2026),	[arXiv:2504.06133 [gr-qc]].
\bibitem{m7}K. Malakar, R. Mazumdar, M. M. Gohain, K. Bhuyan, arXiv:2509.03053 [gr-qc].
\bibitem{m8}S. Bhattacharjee, Int. J. Mod. Phys. A 36, 27, 2150200 (2021), 	arXiv:2103.15312 [gr-qc].
\bibitem{m9}R. J. Yang, Y. B. Shi, Phys. Dark Universe 46 (2024) 101645,  [arXiv:2402.07205 [gr-qc]].
\bibitem{m10}D. S. Pereira, F. S.N. Lobo, J. P.  Mimoso,  Universe 12(9), 267 (2026), [arXiv:2409.04623 [gr-qc]].
\bibitem{m11}D. F. P. Cruz, D. S. Pereira, F. S.N. Lobo, Nucl. Phys. B 1023, 117304 (2026), [arXiv:2509.17218 [gr-qc]].
\bibitem{m12}S. S. Mishra, S. Mandal, P.K. Sahoo, Phys. Lett. B 842 (2023) 137959. [arXiv:2302.07558].
\bibitem{m13}S. S. Mishra, A. Bhat, P.K. Sahoo,  Europhys. Lett. 146 (2024) 29001, [arXiv:2404.00577].
\bibitem{m14}R. J. Yang, arXiv:2610.27020 [gr-qc].
\bibitem{m15}K. Atazadeh, Annals of Physics 446,169133 (2022).
\bibitem{m16}E.V. Arbuzova, A.D. Dolgov, Phys. Part. Nucl. 50 (2019) 6, 850-943.
\bibitem{m17}S. Das, M. Fridman, G. Lambiase, E. C. Vagenas, Phys. Lett. B 824 , 13648  (2022), [arXiv:2107.02077 [gr-qc]].
\bibitem{m18}P. Goodarzi, H. Mohseni Sadjadi, R. Darabi, arXiv:2607.25491 [gr-qc].
\bibitem{Smolin1}
J. Magueijo and L. Smolin, Class. Quant. Grav. 21, 1275 (2004), [arXiv:gr-qc/0305055].
\bibitem{Ling}
Y. Ling, JCAP 0708, 017 (2007), [arXiv:gr-qc/0609129].
\bibitem{ensemble}
Y. Ling, Q. Wu, Phys. Lett. B 687, 103 (2010), [arXiv:0811.2615 [gr-qc]].
\bibitem{black}
Y. Ling, X. Li, H. Zhang, Mod. Phys. Lett. A 22, 2749 (2007), [arXiv:0512084 [gr-qc]].
\bibitem{black1}
Z. W. Feng, S. Z. Yang, H L. Li, X. T. Zu, [arXiv:1608.06824 [physics.gen-ph]]
\bibitem{Smolin2}
C. E. Mota, L. C. N. Santos, G. Grams, F. M. da Silva, and D. P. Menezes, Phys. Rev. D \textbf{100}, 024043 (2019), [arXiv:1905.01250 [astro-ph.HE]].
\bibitem{bh2} P. Galan, G. A. M. Marugan, Phys. Rev. D 74 (2006) 044035.
\bibitem{Fried}A. Chatrabhuti, V. Yingcharoenrat, P. Channuie, 	Phys. Rev. D93 (2016) 043515, [arXiv:1510.09113 [gr-qc]].
\bibitem{Meg} E. Megias, E. Ruiz Arriola, L.L. Salcedo, Phys. Rev. D 99, 074020 (2019), [arXiv:1812.09365 [hep-ph]].
\bibitem{Planck}
Planck Collaboration, N. Aghanim \textit{et al.}, Astron. Astrophys. \textbf{641}, A6 (2020), arXiv:1807.06209 [astro-ph.CO].





















\end{thebibliography}
\end{document}